\documentclass[pra,twocolumn,superscriptaddress,10pt,noshowpacs]{revtex4}
\usepackage[english]{babel}
\usepackage[T1]{fontenc}
\usepackage[utf8]{inputenc}
\usepackage{graphicx,epstopdf}
\usepackage{amssymb}
\usepackage{amsmath}
\usepackage{float}
\usepackage{bbm}

\usepackage{amsfonts}
\usepackage{bbm}
\usepackage{color}
\usepackage{latexsym}
\usepackage{caption}
\usepackage{subcaption}
\usepackage{times,txfonts}
\usepackage{color,soul}
\usepackage{listings}
\usepackage{bbold}
\usepackage{mathrsfs}
\usepackage[pdftex,plainpages=false,colorlinks=true,citecolor=blue,linkcolor=blue,urlcolor=blue,filecolor=green,bookmarksopen=true]{hyperref}
\usepackage{hyperref}
\usepackage{cancel}
\begin{document}

	\title{Self-dual Chern-Simons vortices on localized curved surfaces}

	\author{S. B. B. Almeida}
	\email{samuelbastos@fisica.ufc.br}
	\affiliation{Universidade Federal do Cear\'a, Departamento de F\'{i}sica, 60455-760, Fortaleza, CE, Brazil}

    \author{D. F. S. Veras}
	\email{diego.veras@ufca.edu.br}
	\affiliation{Universidade Federal do Cariri, Centro de Ci\^{e}ncias e Tecnologia, Juazeiro do Norte, CE, Brazil}

	\author{J. E. G. Silva}
	\email{euclides@fisica.ufc.br}
	\affiliation{Universidade Federal do Cear\'a, Departamento de F\'{i}sica, 60455-760, Fortaleza, CE, Brazil}

    \author{C. A. S. Almeida}
	\email{carlos@fisica.ufc.br}
	\affiliation{Universidade Federal do Cear\'a, Departamento de F\'{i}sica, 60455-760, Fortaleza, CE, Brazil}

	\date{\today}

	\begin{abstract}
	We study self-dual vortices of the $(2+1)$-dimensional Abelian Chern-Simons-Higgs model on an asymptotically flat surface of revolution with a localized ring-shaped deformation, with embedding $z(r)=\alpha(r-b)^2/[(r-b)^4+1]$. The surface is smooth at the origin for $b=0$ and $b=1$ only, whereas other values of $b$ produce a conical singularity. The Bogomol'nyi bound, the quantization of the magnetic flux, the energy $E=\pi|n|v^2$ and the maximum of the magnetic field are independent of the geometry. We solve the radial self-dual equations for $b=0$ and unit vorticity and describe the solutions in terms of both the circumferential radius $r$ and the proper radial distance $s$. As the amplitude $\alpha$ increases, the Higgs field remains close to the symmetric phase over the whole bump, and the magnetic field and the energy concentrate in a ring on the outer flank of the deformation. In terms of $r$, this ring is about three times narrower for $\alpha=20$, whereas in terms of $s$ it keeps approximately the width of the flat case and is displaced outward by an amount of the order of the excess length of the bump. The attenuation of the radial electric field is mostly a metric effect, since its orthonormal component decreases by only $15\%$.	
	\end{abstract}

	\maketitle
	\section{Introduction}
Recent advances in superconductivity have increasingly highlighted the interplay between electronic order, topology and geometry \cite{sato2017topological,alicea2012new}. Beyond the discovery of new superconducting platforms, such as high-pressure hydrides, nickelates and topological superconductors \cite{sato2017topological,drozdov2015conventional,wang2024experimental}, considerable attention has been devoted to low-dimensional systems in which superconducting properties can be modified through strain, lattice deformations and engineered geometries \cite{yang2021strain,kim2023strain}. In particular, the observation of correlated and superconducting phases in moir\'{e} materials and other two-dimensional structures has reinforced the idea that geometric effects may play an active role in determining the behavior of collective excitations \cite{cao2018unconventional,andrei2020graphene}.

These developments motivate the investigation of effective field theories in curved backgrounds, where geometric deformations can influence the structure of vortices, magnetic flux distributions and other topological properties of the system \cite{topological,torma2022superconductivity,turner2010vortices,flood2018chern}.
An efficient approach to constructing theoretical models of superconductivity in the mean-field regime involves using the Chern--Simons--Ginzburg--Landau (CSGL) model, in which the Lagrangian is modified by including the Chern--Simons topological term \cite{Zhang} in (2+1) dimensions. The presence of this term also allows for the existence of vortex-like solutions which, in this context, carry electric charge of topological and fractional nature, establishing a direct connection with anyon models and the fractional Hall effect \cite{Zhang02,Mulligan,Frohlich,Lopez}. It is known that Abrikosov vortices arise naturally in the Ginzburg--Landau theory applied to type II superconductors \cite{Abrikosov}. The Chern-Simons term endows the gauge field with a topological mass and allows for the study of anyonic self-dual solutions without breaking gauge symmetry. In general, the Maxwell term is present in the Lagrangian of the model \cite{Hansson,Fradkin,Banks,Boyanovsky}. However, we will consider the case where only the Chern-Simons term carries the gauge field dynamics. This is the regime of large distances and low energies, where the Chern-Simons term, with fewer derivatives, dominates over the Maxwell term \cite{Jackiw}. In this limit, and for a sixth-order potential, Jackiw and Weinberg \cite{Jackiw} and Hong, Kim and Pac \cite{HKP} found self-dual vortices that carry electric charge proportional to the magnetic flux and whose magnetic field vanishes at the core and is concentrated on a ring.

Inspired by a wide range of studies in condensed matter, including those in (2+1) dimensions, that involve curvature \cite{Almeida,Furtado,Atanasov,watanabe2015electronic,atanasov2010tuning,flouris2022curvature,yecsiltacs2018dirac,euclides1,Monteiro}, we investigate in this work how localized geometric deformations modify these self-dual solutions. Two-dimensional materials are not perfectly flat \cite{Katsnelson:2007, Vozmediano:2010}, and their deformations can be interpreted as changes in the medium where the fields propagate. In order to model such localized deformations, we assume an axially symmetric bump geometry, whose height and width are controlled by two parameters.

Self-dual Chern-Simons vortices in a background metric have been studied by several authors. Schiff showed that, for particular choices of the metric, the radial self-dual equations are integrable and reduce to a degenerate case of the third Painlev\'e equation \cite{Schiff}. Chen, Hastings, McLeod and Yang analyzed the radial problem for a general radial weight, including a symmetric gravitational background, and proved existence and uniqueness of the radial topological solutions \cite{CHMY}. Kim and Kim obtained the Bogomol'nyi bound in a background metric and studied self-dual vortices on Riemann surfaces \cite{topological}. Choe proved the existence of multivortex solutions in a background metric \cite{Choe2001}. Flood and Speight studied the Chern-Simons deformation of vortices on compact domains \cite{flood2018chern}. In condensed matter, Turner, Vitelli and Nelson reviewed the behavior of vortices on curved surfaces in superfluids, superconductors and liquid crystals \cite{turner2010vortices}. Carvalho-Santos et al. showed that the energy and the stability of vortices in the Heisenberg model depend on the geometry of surfaces with cylindrical symmetry \cite{CarvalhoSantos}.

Here we consider an asymptotically flat surface of revolution with a localized ring-shaped deformation. We show that the Bogomol'nyi bound, the quantization of the flux and the maximum of the magnetic field are independent of the geometry, and that the surface is smooth at the origin only for two values of the parameter $b$ that sets the position of the ring. For the smooth case $b=0$, we solve the self-dual equations numerically and describe the vortex in terms of both the circumferential radius and the proper radial distance along the surface. In terms of the circumferential radius, the vortex appears compressed as the amplitude of the deformation grows, whereas in terms of the proper distance its core grows and its magnetic ring keeps approximately the width of the flat case. We also show that the Higgs field is exponentially suppressed over the bump and that most of the attenuation of the electric field is due to the metric factor.

We adopt the mostly minus signature convention for the metric. In Section \ref{model} we present the model and the definitions employed. In Section \ref{bogo} we discuss the Bogomol'nyi equations on curved surfaces. In Section \ref{geo} we introduce and analyze the deformation, and in Section \ref{sol} we present the vortex solutions. In Section \ref{ener} we analyze the energy density, and our conclusions and perspectives are presented in Section \ref{conc}.

\section{The model}\label{model}
Let us consider the action for the Chern-Simons-Higgs model in a curved $2+1$ dimensional spacetime \cite{topological}
    \begin{equation}\label{eq01}
		S=\int d^3x\sqrt{|g|}\left\{\frac{1}{2}D_\mu\phi\overline{D^\mu\phi}-V(|\phi|)+\frac{\kappa}{2}\frac{\epsilon^{\alpha\beta\gamma}}{\sqrt{|g|}}A_\alpha \partial_\beta A_\gamma\right\}\,,
	\end{equation}
where $D_\mu=\nabla_\mu-iqA_\mu$ is the gauge covariant derivative in a curved spacetime and $V(|\phi|)$ is the sixth-order potential \cite{Jackiw,topological}
	\begin{equation}
		V(|\phi|)=\frac{q^4}{8\kappa^2}\left(v^2-|\phi|^2\right)^2|\phi|^2\,.
	\end{equation}

The sixth power of $|\phi|$ is the highest one allowed by power-counting renormalizability in $(2+1)$ dimensions \cite{del1997algebraic,del1998algebraic}. When the gauge field is coupled to matter, the $\beta$-function of the Chern-Simons coupling vanishes to all orders of perturbation theory, and this result holds also on curved three-dimensional manifolds with the topology of flat space and asymptotically vanishing curvature \cite{delcima1998JHEP}, which is the case of the surfaces considered here.
    The curved covariant derivative acts on a vector $A^\nu$ as $\nabla_\mu A^{\nu}\equiv \partial_\mu A^{\nu}+\Gamma^{\nu}_{\mu\lambda}A^{\lambda}$.
For a scalar field we have $\nabla_\mu\phi = \partial_\mu\phi$, and for a torsion-free connection
\begin{equation}
	\epsilon^{\alpha\beta\gamma} A_\alpha (\nabla_\beta A_\gamma) = \epsilon^{\alpha\beta\gamma} A_\alpha (\partial_\beta A_\gamma - \Gamma^\lambda_{\beta\gamma} A_\lambda)=\epsilon^{\alpha\beta\gamma} A_\alpha\partial_\beta A_\gamma\,,
\end{equation}
so that the Chern-Simons term does not depend on the metric.
The Noether current for the $U(1)$ symmetry $\phi \to e^{i\alpha}\phi$ is given by
	\begin{equation}
		\mathcal{J}^\mu=\sqrt{|g|}\left[\frac{iq}{2}\left(\phi\partial^\mu\overline{\phi}-\overline{\phi}\partial^\mu\phi\right)-q^2A^\mu|\phi|^2\right]\,,
	\end{equation}
	so we have the charge density
	\begin{equation}
		\rho=\frac{\mathcal{J}^0}{\sqrt{|g|}}=-q^2A_0|\phi|^2\,,
	\end{equation}
	with $\rho=\frac{dQ}{d\tau_{inv}}=\frac{1}{\sqrt{|g|}}\frac{dQ}{d\tau}$, where $d\tau_{inv}$ is the invariant volume element.

In $2+1$ dimensions the field strength $ F_{\mu\nu}=\partial_\mu A_\nu-\partial_\nu A_\mu$ has the components
\begin{equation}
    B=\frac{F_{21}}{\sqrt{|g|}}
\end{equation}
and
    \begin{equation}
	E^j=F^{j0}=g^{ij}\partial_iA_0\,,
\end{equation}
where $A_0$ is given by \eqref{eq03}.
    For static solutions the equations of motion are
	 	\begin{equation}
	 	\frac{1}{\sqrt{|g|}}D_i\left(\sqrt{|g|}D^i\phi\right)=q^2A^2_0\phi-2\frac{\partial V}{\partial\overline{\phi}}\,,
	 \end{equation}
      \begin{equation}\label{eq03}
	 	q^2A_0|\phi|^2=\kappa B\,,
	 \end{equation}
     and the current is
	 \begin{equation}
	 	\mathcal{J}^k=\kappa \epsilon^{ki}\partial_iA_0\,.
	 \end{equation}
The charge density is proportional to the magnetic field, $\rho=-\kappa B$, and the total charge is
	 \begin{equation}
	 	Q=\int d^2x\sqrt{|g|} \rho=-\kappa \Phi_B\,,
	 \end{equation}
where the magnetic flux over the curved surface is
	 \begin{equation}
	 	\Phi_B=\int d^2x\sqrt{|g|}B=\int d^2x F_{21}\,.
	 \end{equation}

	 The action \eqref{eq01} yields an energy bounded from below. Using $B=\epsilon_{ji}\partial_iA_j/\sqrt{|g|}$ and integrating by parts we find
	\begin{equation}
		\frac{\kappa}{2}\epsilon^{\alpha\beta\gamma}A_\alpha\partial_\beta A_\gamma=\frac{\kappa}{2}\epsilon^{ij}\left[A_0\partial_i A_j-A_0\partial_j A_i\right]=-\kappa A_0B\,.
	\end{equation}
	Since we are considering static solutions, the energy is $E=-\int d^2x \mathcal{L}$, that is,
	\begin{equation}
		E=\int d^2x \sqrt{|g|}\left\{-\frac{1}{2}D_\mu\phi\overline{D^\mu\phi}+V(|\phi|)+\kappa A_0 B \right\}\,.
	\end{equation}
	 Since $A_0$ is an auxiliary field, we can use Eq.~\eqref{eq03} to eliminate it and obtain
	\begin{equation}\label{eq07}
		E=\int d^2x \left[\sqrt{|g|}\left\{-\frac{1}{2}g^{ij}D_i\phi\overline{D_j\phi}+\frac{1}{2}q^2A^2_0|\phi|^2+V(|\phi|)\right\}\right]\geq0\,,
	\end{equation}
	where $-g^{ij}D_i\phi\overline{D_j\phi}\geq0$. Therefore, the energy is positive definite.

\section{Bogomol'nyi equations on a curved surface}\label{bogo}
The Bogomol'nyi procedure in a background metric \cite{topological} leads to the self-dual equations
\begin{equation}\label{eq47}
	\begin{cases}
		D_i\phi\mp i\sqrt{|g|}\epsilon_{ij}g^{jk}D_k\phi=0
		\\
		B=\pm\dfrac{q^3}{2\kappa^2}\left(v^2-|\phi|^2\right)|\phi|^2
	\end{cases}\,.
\end{equation}
For a flat surface, $g_{(\mu\nu)}=\operatorname{diag}(1,-1,-r^2)$, we recover the self-dual equations of Refs.~\cite{Jackiw,HKP}.

We consider the vortex on a curved surface with axial symmetry.
The spacetime metric has the form
\begin{eqnarray}
    ds^{2}_{3} &=& g_{\mu\nu}dx^{\mu}dx^{\nu}\nonumber\\
    &=&dt^{2}-\gamma_{ij}dx^{i}dx^{j},
\end{eqnarray}
where the $2D$ surface metric is $ds^{2}_{2}= \gamma_{ij}dx^{i}dx^{j}$.
For a static surface with axial symmetry with respect to the $z$ axis, it is useful to adopt cylindrical coordinates $(r,\theta, z(r))$, where $z(r)$ is the function that describes the profile of the surface. Hence, the $2D$ metric can be written as
\begin{eqnarray}\label{func}
ds_{2}^2 &=&\left(1+\left(\frac{dz}{dr}\right)^2\right)dr^2+r^2d\theta^2 \nonumber\\
&=& (1+f(r))dr^2+r^2d\theta^2,
\end{eqnarray}
where  $f(r)=\left(dz/dr\right)^2$. The coordinate $r$ is the circumferential radius, since the circle of constant $r$ has length $2\pi r$.
Accordingly, the spacetime metric reads
\begin{equation}
	g_{(\mu\nu)}=\operatorname{diag}(1,-\left(1+f(r)\right),-r^2)\,.
\end{equation}
We consider asymptotically flat surfaces, $f(r)\rightarrow 0$ as $r\rightarrow\infty$.

Since the surface is asymptotically flat, the scalar field reaches the vacuum expectation value for $r\rightarrow\infty$, and we adopt the usual vortex ansatz \cite{Burzlaff, Bazeia}
\begin{equation}
	\label{ansatz}
    \begin{cases}
		\phi(r, \theta) = v h(r) e^{in\theta}
		\\
		A_\theta=\dfrac{a(r)-n}{q}
	\end{cases}\,.
\end{equation}
The relation between $A_\theta$ and the orthonormal component of the vector potential is discussed in Appendix~\ref{forms}. Substituting the ansatz (\ref{ansatz}) into the self-dual equations (\ref{eq47}) yields the nonlinear coupled system
\begin{equation}\label{eq08}
	\begin{cases}
		h'(r)=h(r)a(r)\chi(r)
		\\
		a'(r)=\pm\dfrac{q^4v^4}{2\kappa^2 }h^2(r)\left(h^2(r)-1\right)\gamma_{\theta\theta}\chi(r)
		\\
	\end{cases}\,,
\end{equation}
where $\chi(r)=\sqrt{\gamma_{rr}/\gamma_{\theta\theta}}$, with $\gamma_{rr}=1+f(r)$ and $\gamma_{\theta\theta}=r^2$, so that $\gamma_{\theta\theta}\chi=r\sqrt{1+f}$. The curved geometry adds inhomogeneity to the vortex equations through the function $\chi$. The system \eqref{eq08} is of first order and has a regular singular point at $r=0$. Regularity of the fields at the origin requires $h(r)\simeq C r^n$ and $a(0)=n$, and the condition $h(\infty)=1$, $a(\infty)=0$ then fixes the single free parameter $C$.

The existence and uniqueness of this solution follow from known results. With $u=\ln h^2$ and $\tau=\ln\rho$, where
\begin{equation}\label{rho}
\rho(r)=r\exp\left[-\int_r^\infty\frac{\sqrt{1+f(r')}-1}{r'}\,dr'\right]
\end{equation}
is the conformal radius of the surface, Eqs.~\eqref{eq08} with the upper sign reduce to
\begin{equation}\label{chmy}
\frac{d^2u}{d\tau^2}+2\lambda\,r^2\,e^{u}\left(1-e^{u}\right)=0\,,\qquad \lambda=\frac{q^4v^4}{2\kappa^2}\,,
\end{equation}
with $u\simeq 2n\tau$ as $\tau\to-\infty$. Since $r^2$ is an increasing function of $\tau$, Eq.~\eqref{chmy} belongs to the class studied by Chen, Hastings, McLeod and Yang \cite{CHMY}, whose results guarantee, for each $n$, a unique radially symmetric solution with $u\to0$ at infinity, that is, a unique topological vortex.

The magnetic field is
\begin{equation*}
	B=-\frac{F_{r\theta}}{\sqrt{|g|}}=-\frac{1}{\sqrt{\gamma_{rr}\gamma_{\theta\theta}}}\partial_r\left(\frac{a(r)-n}{q}\right)\,,
\end{equation*}
and, using the second equation in \eqref{eq08},
\begin{equation}\label{Bfield}
	B=-\frac{a'(r)}{q\gamma_{\theta\theta}\chi(r)}=\frac{q^3v^4}{2\kappa^2}\,h^2(r)\left(1-h^2(r)\right)\,.
\end{equation}
The magnetic field depends on the geometry only through $h$, and its maximum,
\begin{equation}\label{Bmax}
B_{\max}=\frac{q^3v^4}{8\kappa^2}\,,
\end{equation}
attained where $h^2=1/2$, is the same for every surface. The total flux is also independent of the geometry,
\begin{equation}\label{flux}
	\Phi_B=-\int \sqrt{|g|}drd\theta\frac{a'(r)}{q\gamma_{\theta\theta}\chi(r)}=-\frac{2\pi}{q}\int^{\infty}_{0} a'(r)dr=\frac{2\pi n}{q}\,,
\end{equation}
as expected from the topological nature of the solution. The energy \eqref{eq07} saturates the Bogomol'nyi bound
\begin{equation}
E=\frac{qv^2}{2}|\Phi_B|=\pi|n|v^2\,.
\end{equation}
From Eq.~\eqref{eq03}, $A_0=qv^2(1-h^2)/2\kappa$, and the radial electric field is
	\begin{equation}\label{Er}
	E_r=-\partial_rA_0=\frac{qv^2}{\kappa}\,h(r)h'(r)\,,\qquad E^r=\frac{E_r}{\gamma_{rr}}\,,
\end{equation}
where $E^r$ is the contravariant coordinate component.
In the numerical results we set $q=\kappa=v=1$. The length scale of the vortex, $m^{-1}=\kappa/q^2v^2$, is then equal to one.

\section{Modified bump geometry}\label{geo}
\begin{figure*}[t]
	\centering
	\includegraphics[width=0.45\textwidth]{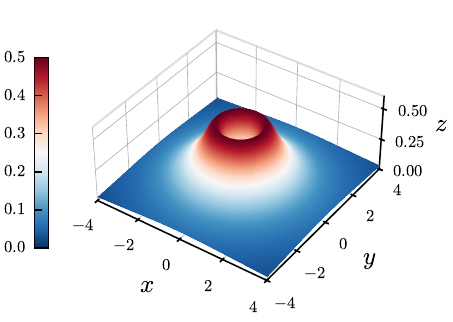}\hfill
	\includegraphics[width=0.45\textwidth]{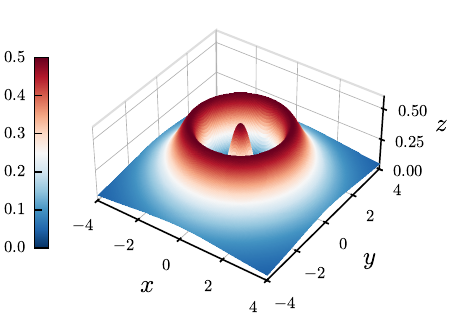}
	\caption{Surfaces defined by Eq.~\eqref{bumpy} with $\alpha=1$, for $b=0$ (left) and $b=1$ (right).}
	\label{fig08}
\end{figure*}

Let us now consider a specific surface with a localized curvature. Several bump surfaces have been studied in the literature, such as the Gaussian bump \cite{Almeida, de2007charge}. We consider the localized deformation
\begin{equation}
\label{bumpy}
	z(r)=\alpha\frac{(r-b)^2}{(r-b)^4+1}\,,
\end{equation}
where $\alpha$ is the amplitude of the deformation and $b$ sets its position. The function $z$ has its minimum at $r=b$ and its maxima, of height $\alpha/2$, at $r=b\pm1$. For $b=0$ the surface has a depression at the origin surrounded by a single ring at $r=1$, while for $b=1$ it has a peak at the origin, a valley at $r=1$ and a ring at $r=2$. The width of the deformation is fixed to one by the constant term in the denominator of Eq.~\eqref{bumpy}. The two geometries are shown in Fig.~\ref{fig08}.

The embedding function \eqref{bumpy} must be examined at the origin, since $r=\sqrt{x^2+y^2}$ is not differentiable at $(x,y)=(0,0)$. Taking the limit $r\to0$, we obtain
\begin{equation}
\lim_{r\to0}z(r)=\frac{\alpha b^2}{b^4+1}\,,
\end{equation}
which is finite for any value of $b$. The radial derivative is
\begin{equation}
z'(r)=\frac{2\alpha(r-b)\left[1-(r-b)^4\right]}{\left[(r-b)^4+1\right]^2}\,,
\end{equation}
and, consequently,
\begin{equation}\label{zp0}
z'(0)=-\frac{2\alpha b(1-b^4)}{(1+b^4)^2}\,.
\end{equation}
For generic values of $b$, such as $b=0.5$ and $b=1.5$, we have $z'(0)\neq0$. In this case the gradient
\begin{equation}
\nabla z=z'(r)\left(\frac{x}{r},\frac{y}{r}\right)
\end{equation}
does not have a well-defined limit at the origin, and the surface has a conical singularity there. Near the origin the metric \eqref{func} becomes $(1+z'(0)^2)dr^2+r^2d\theta^2$, which describes a cone with angular deficit $2\pi\left[1-1/\sqrt{1+z'(0)^2}\right]$. In this case the behavior of the scalar field at the origin also changes, and we do not consider these values of $b$ here. In contrast, for $b=0$ and $b=1$ we have $z'(0)=0$, and the embedding function behaves as
\begin{equation}\label{z1}
z(r)=\begin{cases}\alpha r^2+\mathcal{O}(r^6)\,, & b=0\,,\\[2pt] \dfrac{\alpha}{2}-\alpha r^2+\mathcal{O}(r^3)\,, & b=1\,,\end{cases}
\end{equation}
so that the surface is smooth at the center. In both cases the radial deformation function $f(r)=[z'(r)]^2$ behaves as
\begin{equation}\label{z2}
f(r)=4\alpha^2r^2+\mathcal{O}(r^3)\,.
\end{equation}

\begin{figure}[t]
	\centering
	\includegraphics[width=\columnwidth]{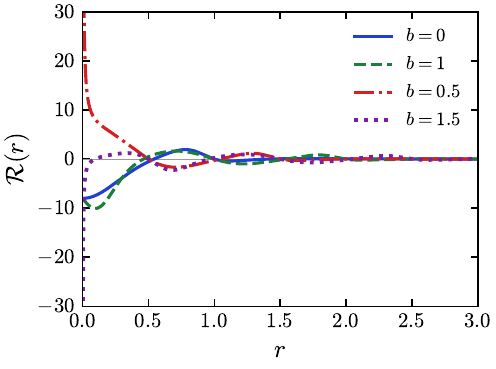}
	\caption{Scalar curvature for $\alpha=1$ and several values of $b$. For $b=0.5$ the curvature diverges at the origin toward $+\infty$, and for $b=1.5$ toward $-\infty$. For $b=0$ and $b=1$ it is finite at the origin, in agreement with Eqs.~\eqref{z1} and \eqref{z2}.}
	\label{fig16}
\end{figure}

The function $f(r)$ in \eqref{func} is given by
\begin{equation}
	f(r)=\left(\frac{2 \alpha  (r-b)}{(r-b)^4+1}-\frac{4 \alpha  (r-b)^5}{\left((r-b)^4+1\right)^2}\right)^2\,.
\end{equation}
For fixed $b$, it is proportional to $\alpha^2$. The scalar curvature is given by the contraction $\mathcal{R}=g^{\mu\nu}R_{\mu\nu}$, where $R_{\mu\nu}=R^{\rho}{}_{\mu\rho\nu}$ is obtained from the Riemann tensor
\begin{equation}
R^\rho{}_{\sigma\mu\nu}
=
\partial_\mu\Gamma^\rho_{\nu\sigma}
-\partial_\nu\Gamma^\rho_{\mu\sigma}
+\Gamma^\rho_{\mu\lambda}
\Gamma^\lambda_{\nu\sigma}
-\Gamma^\rho_{\nu\lambda}
\Gamma^\lambda_{\mu\sigma}\,,
\end{equation}
and we obtain
\begin{equation}\label{curv}
\mathcal{R}(r)=-\frac{f'(r)}{r (f(r)+1)^2}\,.
\end{equation}
With the mostly minus signature, $\mathcal{R}=-2K$, where $K$ is the Gaussian curvature of the surface. Although $f(r)$ is finite at the origin, the factor $1/r$ in Eq.~\eqref{curv} makes $\mathcal{R}$ diverge as $r\to0$ unless the linear term in the Taylor expansion of $f$ vanishes, as can be seen in Fig.~\ref{fig16}. For $b=0$ and $b=1$, Eq.~\eqref{z2} gives the finite value $\mathcal{R}(0)=-8\alpha^2$, which corresponds to a positive Gaussian curvature $K(0)=4\alpha^2$ at the bottom of the depression ($b=0$) or at the top of the central peak ($b=1$). The regularity of the geometry at the origin therefore depends on the deformation parameters and is not guaranteed by the asymptotic flatness of the surface. Away from the origin the deformation generates alternating regions of positive and negative curvature, and $\mathcal{R}\to0$ as $r\to\infty$.

% Figuras retiradas: figD08 (f(r) para alpha = 1; 1.5; 2, redundante porque f
% \'{e} proporcional a alpha^2) e figD19 (R variando alpha, substitu\'{\i}da por R(0) = -8 alpha^2).

\section{Vortex solutions on the bump}\label{sol}
In what follows we take $b=0$, for which the surface is smooth at the origin and the deformation consists of a single ring at $r=1$. With $q=\kappa=v=1$, the vortex size $m^{-1}$ and the width of the bump are both equal to one, so that $m$ sets the ratio between the two scales. We keep $m=1$ and vary the amplitude $\alpha$.

We solved the system \eqref{eq08} with $n=1$ by two independent procedures. In the first, we integrated backward from $r=15$, with $h(15)=1$, using a fourth-order Runge--Kutta method with step $\Delta r=-0.001$, and adjusted $a(15)$ by shooting. For $\alpha=8$ this gives $a(15)=1.02\times10^{-6}$ and $a(0.001)=0.9967$, so that the condition at the origin is satisfied to within $0.3\%$. In the second, we integrated forward from the origin in the variable $\ln h$, which avoids the underflow of $h$ inside the bump, and determined $\ln C$ by bisection. The two procedures give the same profiles within the resolution of the figures, and the figures and Table~\ref{tab1} were obtained with the second one. In all cases the numerical solutions give $E/\pi=1$ and $q\Phi_B/2\pi=1$ to within $10^{-5}$, and $B_{\max}=1/8$, in agreement with Eq.~\eqref{Bmax}.

The solutions can be described in terms of two radial measures. Together with the circumferential radius $r$, we use the proper radial distance from the center along the surface,
\begin{equation}\label{sdist}
s(r)=\int_0^r\sqrt{1+f(r')}\,dr'\,.
\end{equation}
The two measures differ by the excess length accumulated on the flanks of the bump, whose total value is $L=\int_0^\infty\left(\sqrt{1+f}-1\right)dr$. Figure~\ref{figsr}(a) shows $s(r)$. For $\alpha=20$ the proper distance from the center to the outer flank of the bump, at $r=2$, is $s\simeq15.5$, and the total excess length is $L\simeq15.8$.

\begin{figure}[t]
	\centering
	\includegraphics[width=\columnwidth]{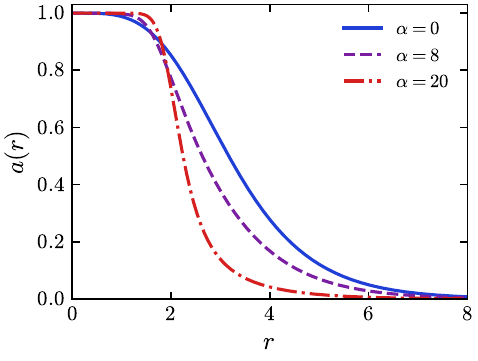}
	% Figura original do Diego com os mesmos dados: Figures2/figD05
	\caption{Gauge field profile $a(r)$ for $n=1$, $b=0$ and $q=\kappa=v=1$.}
	\label{fig09}
\end{figure}
\begin{figure}[t]
	\centering
	\includegraphics[width=\columnwidth]{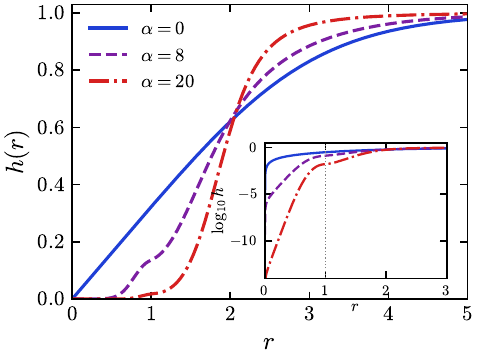}
	% Figura original do Diego com os mesmos dados: Figures2/figD04
	\caption{Higgs field profile $h(r)$ for $n=1$ and $b=0$. The inset shows $\log_{10}h$, and the dotted line marks the crest of the bump at $r=1$.}
	\label{fig11}
\end{figure}

Figures~\ref{fig09} and \ref{fig11} show $a(r)$ and $h(r)$. For $\alpha=0$ we recover the flat solution. As $\alpha$ increases, the radius where $h=1/2$ grows slightly, from $r_{1/2}=1.57$ to $1.91$ for $\alpha=20$, while the transition to the vacuum becomes narrower in $r$, the distance between the points where $h=1/2$ and $h=0.9$ decreasing from $1.98$ to $0.67$. Inside the bump the Higgs field is strongly suppressed. Where $a\simeq n$, the first of Eqs.~\eqref{eq08} integrates to
\begin{equation}\label{supp}
h(r)\simeq C\,r^n\exp\left[n\int_0^r\frac{\sqrt{1+f(r')}-1}{r'}\,dr'\right]\,.
\end{equation}
The logarithmic derivative of $h$ is therefore enhanced on the flanks of the bump, where $f$ is large, and returns to the flat value $n/r$ at the crest $r=1$, where $f=0$. This produces the shoulder of $h$ at $r=1$ seen for $\alpha=8$ in Fig.~\ref{fig11}. For $\alpha=20$ the shoulder is still present, but it occurs at $h(1)\simeq0.02$ and can only be seen on a logarithmic scale (inset of Fig.~\ref{fig11}). Since the outer part of the solution remains close to the flat one, Eq.~\eqref{supp} also gives the approximate dependence of the shooting parameter on the geometry, $\ln C\simeq\ln C_0-n\Delta$, where $C_0$ is the flat value and
\begin{equation}\label{Delta}
\Delta=\int_0^\infty\frac{\sqrt{1+f(r)}-1}{r}\,dr\,.
\end{equation}
For $\alpha=2$, $8$ and $20$ we find $\ln C-\ln C_0=-1.18$, $-8.78$ and $-26.31$, against $-n\Delta=-1.21$, $-9.05$ and $-27.23$.

\begin{figure*}[t]
	\centering
	\includegraphics[width=0.95\textwidth]{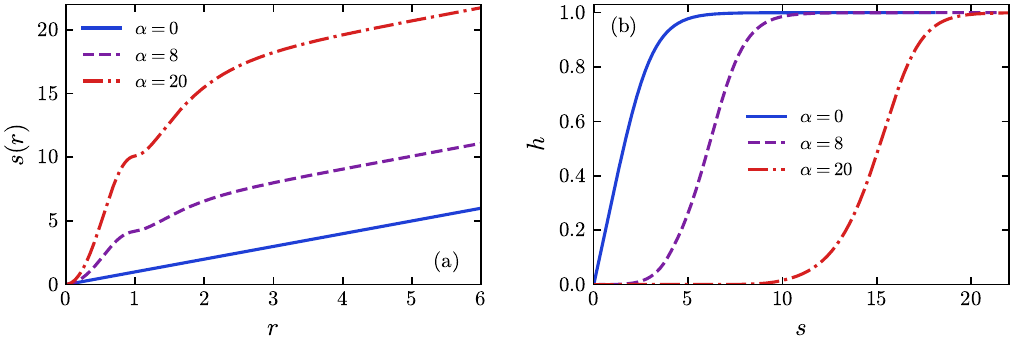}
	\caption{(a) Proper radial distance $s$ as a function of the circumferential radius $r$, Eq.~\eqref{sdist}, for $b=0$. The steep segments correspond to the flanks of the bump, and the slope returns to one at the crest, $r=1$. (b) Higgs field as a function of $s$ for $n=1$.}
	\label{figsr}
\end{figure*}

Measured along the surface, the vortex looks different. Figure~\ref{figsr}(b) shows $h$ as a function of $s$. The point where $h=1/2$ moves from $s_{1/2}=1.57$ to $15.1$ for $\alpha=20$, whereas the width of the transition to the vacuum changes little, the distance between the points where $h=1/2$ and $h=0.9$ going from $1.98$ to $2.28$. The proper area enclosed by the circle where $h=1/2$ grows from $\pi(1.57)^2$ to $\pi(5.01)^2$. The narrowing of the transition in $r$ and the growth of the core in $s$ describe the same configuration: the transition region lies on the outer flank of the bump, where a strip of given proper width covers a small interval of $r$.

\begin{figure*}[t]
	\centering
	\includegraphics[width=0.95\textwidth]{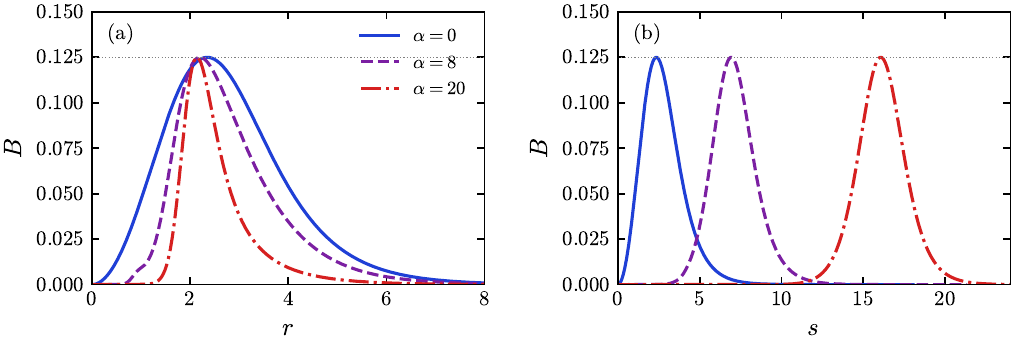}
	% Figura original do Diego para o painel (a), com os mesmos dados: Figures2/figD06
	\caption{Magnetic field for $n=1$ and $b=0$ as a function of (a) the circumferential radius $r$ and (b) the proper radial distance $s$. The dotted line marks $B_{\max}=1/8$, Eq.~\eqref{Bmax}. The line styles are the same in both panels.}
	\label{fig13}
\end{figure*}

The magnetic field \eqref{Bfield} vanishes at the origin and is concentrated on a ring, as in the flat case, and its maximum does not depend on $\alpha$. The curvature changes the position and the width of the ring. Figure~\ref{fig13} shows $B$ as a function of $r$ and of $s$. In terms of $r$, the full width at half maximum of the ring decreases from $2.62$ for $\alpha=0$ to $0.90$ for $\alpha=20$, and its maximum moves slightly inward, from $r_B=2.35$ to $2.14$. In terms of $s$, the maximum moves outward, from $2.35$ to $16.1$, while the width increases only from $2.62$ to $3.11$. The two widths are related by $\Delta r_B\simeq\Delta s_B/\sqrt{1+f(r_B)}$, which gives $1.71$ and $0.85$ for $\alpha=8$ and $20$, against the direct values $1.79$ and $0.90$.

\begin{figure}[t]
	\centering
	\includegraphics[width=\columnwidth]{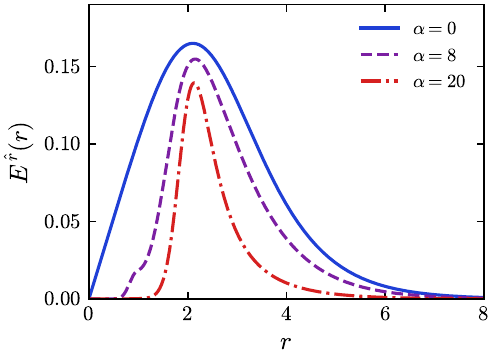}
	% Substitui a Fig. 9 original (componente coordenada E^r, Figures2/figD07).
	\caption{Orthonormal radial component of the electric field, Eq.~\eqref{Ehat}, for $n=1$ and $b=0$.}
	\label{fig14}
\end{figure}

The coordinate component $E^r$ in Eq.~\eqref{Er} includes the factor $1/\gamma_{rr}$. The component measured in an orthonormal frame is
\begin{equation}\label{Ehat}
E^{\hat r}=\sqrt{\gamma_{rr}}\,E^r=\frac{qv^2}{\kappa}\,\frac{a(r)h^2(r)}{r}\,.
\end{equation}
Figure~\ref{fig14} shows $E^{\hat r}$. Its maximum decreases from $0.165$ for $\alpha=0$ to $0.139$ for $\alpha=20$, while the maximum of $E^r$ decreases to $0.041$. Most of the attenuation of $E^r$ is therefore due to the metric factor $1/\sqrt{1+f}$, which is about $1/3$ near the maximum for $\alpha=20$. The small structure of $E^{\hat r}$ near $r=1$ for $\alpha=8$ comes from the shoulder of $h$ discussed above. When $\alpha=0$, the electric field reduces to the flat profile \cite{Jackiw, Bazeia}. The results of this section are summarized in Table~\ref{tab1}.

\begin{table*}[t]
\caption{Observables of the $n=1$ vortex for $b=0$ and $q=\kappa=v=1$. $h(1)$ is the Higgs field at the crest of the bump; $r_{1/2}$ and $s_{1/2}$ locate the point where $h=1/2$ in terms of the circumferential radius and of the proper radial distance; $r_B$ and $s_B$ locate the maximum of $B$, and $\Delta r_B$, $\Delta s_B$ are the corresponding full widths at half maximum; $E^{r}_{\max}$ and $E^{\hat r}_{\max}$ are the maxima of the coordinate and orthonormal radial components of the electric field; $L$ is the excess radial length of the bump. In all cases $E=\pi$, $q\Phi_B=2\pi$ and $B_{\max}=1/8$ to numerical precision.}
\label{tab1}
\begin{ruledtabular}
\begin{tabular}{ccccccccccc}
$\alpha$ & $h(1)$ & $r_{1/2}$ & $s_{1/2}$ & $r_B$ & $s_B$ & $\Delta r_B$ & $\Delta s_B$ & $E^{r}_{\max}$ & $E^{\hat r}_{\max}$ & $L$ \\
\hline
0 & 0.323 & 1.57 & 1.57 & 2.35 & 2.35 & 2.62 & 2.62 & 0.165 & 0.165 & 0.00 \\
2 & 0.298 & 1.60 & 2.16 & 2.32 & 2.95 & 2.50 & 2.65 & 0.156 & 0.164 & 0.65 \\
8 & 0.136 & 1.77 & 6.06 & 2.20 & 6.92 & 1.79 & 2.83 & 0.101 & 0.155 & 5.10 \\
20 & 0.017 & 1.91 & 15.09 & 2.14 & 16.07 & 0.90 & 3.11 & 0.041 & 0.139 & 15.77 \\
\end{tabular}
\end{ruledtabular}
\end{table*}

\section{Energy density}\label{ener}
Using Eq.~\eqref{eq07} and the self-dual equations, the energy per unit radial coordinate reads
\begin{equation}\label{endens}
\mathcal{E}(r)=v^2\,r\sqrt{1+f(r)} \left[\frac{a^2(r) h^2(r)}{r^2}+\frac{q^4v^4}{4\kappa^2}\, h^2(r) \left(1-h^2(r)\right)^2\right]\,,
\end{equation}
with $2\pi\int_0^\infty\mathcal{E}(r)\,dr=\pi|n|v^2$.
\begin{figure}[t]
	\centering
	\includegraphics[width=\columnwidth]{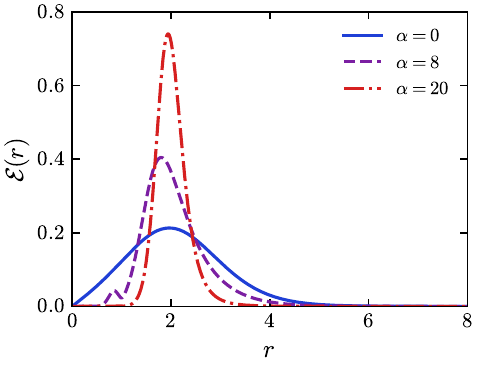}
	% Substitui a Fig. 10 original (Figures2/figD01), que continha apenas o termo de gradiente.
	\caption{Energy density $\mathcal{E}(r)$, Eq.~\eqref{endens}, for $n=1$ and $b=0$. In all cases $2\pi\int_0^\infty\mathcal{E}\,dr=\pi$.}
	\label{fig01}
\end{figure}
Figure~\ref{fig01} shows $\mathcal{E}(r)$ for $n=1$. As $\alpha$ increases, the energy leaves the interior of the bump. The fraction of the energy contained in $r<1$ falls from $11\%$ for $\alpha=0$ to $2\%$ for $\alpha=8$ and $0.04\%$ for $\alpha=20$, and the energy density at the center, which equals $v^2C^2$ for $n=1$, becomes negligible. In terms of $r$, the energy is concentrated in a ring with its maximum at $r\simeq1.8$--$2.0$, and the height of the maximum grows from $0.21$ to $0.74$. In terms of the proper distance, the energy per unit length, $dE/ds=2\pi\mathcal{E}/\sqrt{1+f}$, has a maximum that decreases from $1.34$ to $1.06$ and a width that increases from $2.22$ to $2.65$, in accordance with the behavior of the magnetic field.

\section{Conclusions and perspectives}\label{conc}
% VOZ (Carlos): abertura das conclus\~{o}es.
We have studied self-dual vortices of the Abelian Chern-Simons-Higgs model on an asymptotically flat surface of revolution with a localized ring-shaped deformation. The Bogomol'nyi bound, the quantization of the magnetic flux and the energy $E=\pi|n|v^2$ hold for any such surface, and the maximum of the magnetic field, $q^3v^4/8\kappa^2$, is independent of the geometry. For the embedding \eqref{bumpy}, we have shown that the surface is smooth at the origin only for $b=0$ and $b=1$, whereas other values of $b$ produce a conical singularity.

We have used suitable numerical methods to solve the self-dual equations for $n=1$ and $b=0$, and we have described the solutions in terms of the circumferential radius and of the proper radial distance. As the amplitude of the bump increases, the Higgs field remains close to the symmetric phase over the bump, with a suppression that follows approximately $\ln C\simeq\ln C_0-n\Delta$, and the magnetic field and the energy are concentrated in a ring on the outer flank of the deformation. In terms of $r$ this ring becomes narrower, whereas in terms of the proper distance it keeps approximately the width of the flat case and is displaced outward by an amount of the order of the excess length of the bump. The attenuation of the coordinate component of the radial electric field is mostly a metric effect, since the orthonormal component decreases by only $15\%$ for $\alpha=20$.

All results were obtained for $m=1$, that is, for a vortex whose size is comparable to the width of the bump. The dependence on this ratio and the nontopological sector of the model, in which the flux is not quantized, will be discussed elsewhere. Other extensions of the present work include the interaction between vortices on the deformed surface, the inclusion of the Maxwell term and generalized models with noncanonical kinetic terms, for which the BPS structure is known \cite{Bazeia, Bazeia2011}. Since the model describes charged anyonic vortices, its relation to strained two-dimensional materials \cite{flouris2022curvature,watanabe2015electronic,yecsiltacs2018dirac,Atanasov,atanasov2010tuning} remains qualitative at this stage. In the context of gravitation, the metric could also be treated as a dynamical field, in which case these vortices act as sources for $(2+1)$-dimensional gravity.

\section*{Acknowledgments}
	S. B. B. Almeida thanks the Funda\c{c}\~{a}o Cearense de Apoio ao Desenvolvimento Cient\'{\i}fico e Tecnol\'{o}gico (FUNCAP) for its financial support. C. A. S. Almeida is supported by CNPq/PQ grant No. 303438/2026-6 and by Project UNI-00210-00230.01.00/23 (FUNCAP). D. F. S. Veras thanks FUNCAP for financial support, grant No. BP6-0241-00324.01.00/25 (NUP 31052.002489/2025-39). J. E. G. Silva thanks the Conselho Nacional de Desenvolvimento Cient\'{\i}fico e Tecnol\'{o}gico (CNPq), grant No. 304120/2021-9.

% VOZ (Carlos): conferir a declara\c{c}\~{a}o de uso de IA (per\'{\i}odo e itens).
\textit{Use of AI tools.} The authors used Claude (Anthropic) between October and December 2026 for (i) a critical analysis of the calculations and of the interpretation of the numerical results, (ii) independent numerical checks of the solutions with Python scripts and the preparation of the figures, and (iii) assistance in revising the text. All results were checked by the authors, who take full responsibility for the content of the article.

\section*{Data availability}
The numerical data and the scripts used to generate the figures are available from the corresponding author upon reasonable request.

\appendix
\section{Vortex ansatz}\label{forms}
With the metric $g_{\mu\nu}=\operatorname{diag}(1,-\gamma_{rr},-\gamma_{\theta\theta})$, the covariant and contravariant angular components of the gauge field are related by $A_\theta=g_{\theta\theta}A^\theta=-\gamma_{\theta\theta}A^\theta$. The coordinate basis vector $\partial_\theta$ has length $\sqrt{\gamma_{\theta\theta}}$, and the corresponding unit vector is
\begin{equation}
	\hat{e}_\theta=\frac{1}{\sqrt{\gamma_{\theta\theta}}}\,\partial_\theta\,.
\end{equation}
On the surfaces considered here $\gamma_{\theta\theta}=r^2$, so that the orthonormal component of the vector potential is $A^{\hat\theta}=rA^\theta$. For a vortex with winding number $n$ we take
\begin{equation}
	\vec{A}=A^\theta\partial_\theta=\frac{n-a(r)}{qr}\,\hat{e}_\theta\,,
\end{equation}
which gives $A^\theta=[n-a(r)]/qr^2$ and
\begin{equation}
	A_\theta=-r^2A^\theta=\frac{a(r)-n}{q}\,,
\end{equation}
as in Eq.~\eqref{ansatz}. Regularity at the origin requires $a(0)=n$, and for $a(\infty)=0$ the circulation of $\vec{A}$ along a large circle is $2\pi n/q$, in agreement with Eq.~\eqref{flux}.

%%%%%%%%%%%%%%%%%%%%%%%%%%%%%%%%%%%%%%%%%%%%%%%%%%%%%%%%%%%%%%%%%%%%%%%%%%%%%%%%%%%%%%


\begin{thebibliography}{99}
\bibitem{sato2017topological}
	M.~Sato and Y.~Ando, ``Topological superconductors: a review,'' \emph{Rep.\ Prog.\ Phys.} \textbf{80}, 076501 (2017).

\bibitem{alicea2012new}
	J.~Alicea, ``New directions in the pursuit of Majorana fermions in solid state systems,'' \emph{Rep.\ Prog.\ Phys.} \textbf{75}, 076501 (2012).

\bibitem{drozdov2015conventional}
	A.~P.~Drozdov, M.~I.~Eremets, I.~A.~Troyan, V.~Ksenofontov, and S.~I.~Shylin, ``Conventional superconductivity at 203 kelvin at high pressures in the sulfur hydride system,'' \emph{Nature} \textbf{525}, 73 (2015).

\bibitem{wang2024experimental}
	B.~Y.~Wang, K.~Lee, and B.~H.~Goodge, ``Experimental progress in superconducting nickelates,'' \emph{Annu.\ Rev.\ Condens.\ Matter Phys.} \textbf{15}, 305 (2024).

\bibitem{yang2021strain}
	S.~Yang, Y.~Chen, and C.~Jiang, ``Strain engineering of two-dimensional materials: Methods, properties, and applications,'' \emph{InfoMat} \textbf{3}, 397 (2021).

\bibitem{kim2023strain}
	J.~M.~Kim, M.~F.~Haque, E.~Y.~Hsieh, S.~M.~Nahid, I.~Zarin, K.-Y.~Jeong, J.-P.~So, H.-G.~Park, and S.~Nam, ``Strain engineering of low-dimensional materials for emerging quantum phenomena and functionalities,'' \emph{Adv.\ Mater.} \textbf{35}, 2107362 (2023).

\bibitem{cao2018unconventional}
	Y.~Cao, V.~Fatemi, S.~Fang, K.~Watanabe, T.~Taniguchi, E.~Kaxiras, and P.~Jarillo-Herrero, ``Unconventional superconductivity in magic-angle graphene superlattices,'' \emph{Nature} \textbf{556}, 43 (2018).

\bibitem{andrei2020graphene}
	E.~Y.~Andrei and A.~H.~MacDonald, ``Graphene bilayers with a twist,'' \emph{Nat.\ Mater.} \textbf{19}, 1265 (2020).

\bibitem{topological}
	S.~Kim and Y.~Kim, ``Self-dual Chern-Simons vortices on Riemann surfaces,'' \emph{J.\ Math.\ Phys.} \textbf{43}, 2355 (2002).

\bibitem{torma2022superconductivity}
	P.~T\"{o}rm\"{a}, S.~Peotta, and B.~A.~Bernevig, ``Superconductivity, superfluidity and quantum geometry in twisted multilayer systems,'' \emph{Nat.\ Rev.\ Phys.} \textbf{4}, 528 (2022).

\bibitem{turner2010vortices}
	A.~M.~Turner, V.~Vitelli, and D.~R.~Nelson, ``Vortices on curved surfaces,'' \emph{Rev.\ Mod.\ Phys.} \textbf{82}, 1301 (2010).

\bibitem{flood2018chern}
	S.~P.~Flood and J.~M.~Speight, ``Chern-Simons deformation of vortices on compact domains,'' \emph{J.\ Geom.\ Phys.} \textbf{133}, 153 (2018).

\bibitem{Zhang}
	S.~C.~Zhang, ``The Chern-Simons-Landau-Ginzburg theory of the fractional quantum Hall effect,'' \emph{Int.\ J.\ Mod.\ Phys.\ B} \textbf{6}, 25 (1992).

\bibitem{Zhang02}
	S.~C.~Zhang, T.~H.~Hansson, and S.~Kivelson, ``Effective-field-theory model for the fractional quantum Hall effect,'' \emph{Phys.\ Rev.\ Lett.} \textbf{62}, 82 (1989).

\bibitem{Mulligan}
	M.~Mulligan, C.~Nayak, and S.~Kachru, ``Isotropic to anisotropic transition in a fractional quantum Hall state,'' \emph{Phys.\ Rev.\ B} \textbf{82}, 085102 (2010).

\bibitem{Frohlich}
	J.~Fr\"{o}hlich and P.~A.~Marchetti, ``Quantum field theories of vortices and anyons,'' \emph{Commun.\ Math.\ Phys.} \textbf{121}, 177 (1989).

\bibitem{Lopez}
	A.~Lopez and E.~Fradkin, ``Fractional quantum Hall effect and Chern-Simons gauge theories,'' \emph{Phys.\ Rev.\ B} \textbf{44}, 5246 (1991).

\bibitem{Abrikosov}
	A.~A.~Abrikosov, ``The magnetic properties of superconducting alloys,'' \emph{J.\ Phys.\ Chem.\ Solids} \textbf{2}, 199 (1957).

\bibitem{Hansson}
	T.~H.~Hansson, V.~Oganesyan, and S.~L.~Sondhi, ``Superconductors are topologically ordered,'' \emph{Ann.\ Phys.} \textbf{313}, 497 (2004).

\bibitem{Fradkin}
	E.~Fradkin, ``Superfluidity of the lattice anyon gas and topological invariance,'' \emph{Phys.\ Rev.\ B} \textbf{42}, 570 (1990).

\bibitem{Banks}
	T.~Banks and J.~D.~Lykken, ``Landau-Ginzburg description of anyonic superconductors,'' \emph{Nucl.\ Phys.\ B} \textbf{336}, 500 (1990).

\bibitem{Boyanovsky}
	D.~Boyanovsky, ``Vortices in Landau-Ginzburg theories of anyonic superconductivity,'' \emph{Nucl.\ Phys.\ B} \textbf{350}, 906 (1991).

\bibitem{Jackiw}
	R.~Jackiw and E.~J.~Weinberg, ``Self-dual Chern-Simons vortices,'' \emph{Phys.\ Rev.\ Lett.} \textbf{64}, 2234 (1990).

\bibitem{HKP}
	J.~Hong, Y.~Kim, and P.~Y.~Pac, ``Multivortex solutions of the Abelian Chern-Simons-Higgs theory,'' \emph{Phys.\ Rev.\ Lett.} \textbf{64}, 2230 (1990).

\bibitem{Almeida}
	S.~B.~B.~Almeida, J.~E.~G.~Silva, and C.~A.~S.~Almeida, ``Dirac fermions on a surface with localized strain,'' \emph{Ann.\ Phys.} \textbf{488}, 170385 (2026).

\bibitem{Furtado}
	C.~Furtado, F.~Moraes, and A.~M.~de~M.~Carvalho, ``Geometric phases in graphitic cones,'' \emph{Phys.\ Lett.\ A} \textbf{372}, 5368 (2008).

\bibitem{Atanasov}
	V.~Atanasov and A.~Saxena, ``Helicoidal graphene nanoribbons: Chiraltronics,'' \emph{Phys.\ Rev.\ B} \textbf{92}, 035440 (2015).

\bibitem{watanabe2015electronic}
	M.~Watanabe, H.~Komatsu, N.~Tsuji, and H.~Aoki, ``Electronic structure of helicoidal graphene: Massless Dirac particles on a curved surface with a screw symmetry,'' \emph{Phys.\ Rev.\ B} \textbf{92}, 205425 (2015).

\bibitem{atanasov2010tuning}
	V.~Atanasov and A.~Saxena, ``Tuning the electronic properties of corrugated graphene: Confinement, curvature, and band-gap opening,'' \emph{Phys.\ Rev.\ B} \textbf{81}, 205409 (2010).

\bibitem{flouris2022curvature}
	K.~Flouris, M.~M.~Jimenez, and H.~J.~Herrmann, ``Curvature-induced quantum spin-Hall effect on a M\"{o}bius strip,'' \emph{Phys.\ Rev.\ B} \textbf{105}, 235122 (2022).

\bibitem{yecsiltacs2018dirac}
	\"{O}.~Ye\c{s}ilta\c{s}, ``Dirac equation on the torus and rationally extended trigonometric potentials within supersymmetric QM,'' \emph{Adv.\ High Energy Phys.} \textbf{2018}, 6891402 (2018).

\bibitem{euclides1}
	J.~E.~G.~Silva, \"{O}.~Ye\c{s}ilta\c{s}, J.~Furtado, and A.~A.~Ara\'{u}jo Filho, ``Strain effects on the electronic properties of a graphene wormhole,'' \emph{Eur.\ Phys.\ J.\ Plus} \textbf{139}, 762 (2024).

\bibitem{Monteiro}
	L.~N.~Monteiro, C.~A.~S.~Almeida, and J.~E.~G.~Silva, ``Dirac fermions on wires confined to the graphene M\"{o}bius strip,'' \emph{Phys.\ Rev.\ B} \textbf{108}, 115436 (2023).

\bibitem{Katsnelson:2007}
	M.~I.~Katsnelson, ``Graphene: carbon in two dimensions,'' \emph{Mater.\ Today} \textbf{10}, 20 (2007).

\bibitem{Vozmediano:2010}
	M.~A.~H.~Vozmediano, M.~I.~Katsnelson, and F.~Guinea, ``Gauge fields in graphene,'' \emph{Phys.\ Rep.} \textbf{496}, 109 (2010).

\bibitem{Schiff}
	J.~Schiff, ``Integrability of Chern-Simons-Higgs and Abelian Higgs vortex equations in a background metric,'' \emph{J.\ Math.\ Phys.} \textbf{32}, 753 (1991).

\bibitem{CHMY}
	X.~Chen, S.~Hastings, J.~B.~McLeod, and Y.~Yang, ``A nonlinear elliptic equation arising from gauge field theory and cosmology,'' \emph{Proc.\ R.\ Soc.\ Lond.\ A} \textbf{446}, 453 (1994).

\bibitem{Choe2001}
	K.~Choe, ``Existence of multivortex solutions in the self-dual Chern-Simons-Higgs theory in a background metric,'' \emph{J.\ Math.\ Phys.} \textbf{42}, 5150 (2001).

\bibitem{CarvalhoSantos}
	V.~L.~Carvalho-Santos, F.~A.~Apolonio, and N.~M.~Oliveira-Neto, ``On geometry-dependent vortex stability and topological spin excitations on curved surfaces with cylindrical symmetry,'' \emph{Phys.\ Lett.\ A} \textbf{377}, 1308 (2013).

\bibitem{del1997algebraic}
	O.~M.~Del~Cima, D.~H.~T.~Franco, J.~A.~Helay\"{e}l-Neto, and O.~Piguet, ``Algebraic renormalization of parity-preserving QED$_3$ coupled to scalar matter I: Unbroken case,'' \emph{Phys.\ Lett.\ B} \textbf{410}, 250 (1997).

\bibitem{del1998algebraic}
	O.~M.~Del~Cima, D.~H.~T.~Franco, J.~A.~Helay\"{e}l-Neto, and O.~Piguet, ``Algebraic renormalization of parity-preserving QED$_3$ coupled to scalar matter II: Broken case,'' \emph{Phys.\ Lett.\ B} \textbf{416}, 402 (1998).

\bibitem{delcima1998JHEP}
	O.~M.~Del~Cima, D.~H.~T.~Franco, J.~A.~Helay\"{e}l-Neto, and O.~Piguet, ``On the non-renormalization properties of gauge theories with a Chern-Simons term,'' \emph{J.\ High Energy Phys.} \textbf{02}, 002 (1998).

\bibitem{Burzlaff}
	J.~Burzlaff, A.~Chakrabarti, and D.~H.~Tchrakian, ``Generalised self-dual Chern-Simons vortices,'' \emph{Phys.\ Lett.\ B} \textbf{293}, 127 (1992).

\bibitem{Bazeia}
	D.~Bazeia, E.~da~Hora, C.~dos~Santos, and R.~Menezes, ``Generalized self-dual Chern-Simons vortices,'' \emph{Phys.\ Rev.\ D} \textbf{81}, 125014 (2010).

\bibitem{de2007charge}
	F.~de~Juan, A.~Cortijo, and M.~A.~H.~Vozmediano, ``Charge inhomogeneities due to smooth ripples in graphene sheets,'' \emph{Phys.\ Rev.\ B} \textbf{76}, 165409 (2007).

\bibitem{Bazeia2011}
	D.~Bazeia, E.~da~Hora, C.~dos~Santos, and R.~Menezes, ``BPS solutions to a generalized Maxwell-Higgs model,'' \emph{Eur.\ Phys.\ J.\ C} \textbf{71}, 1833 (2011).

\end{thebibliography}
\end{document}